\documentclass[aps, prl, 10pt, twocolumn, superscriptaddress, preprintnumbers, floatfix]{revtex4-2}

\usepackage[colorlinks=true,breaklinks=true]{hyperref}
\hypersetup{allcolors=[rgb]{0.0 0.0 0.75},linkcolor=[rgb]{0.75 0.05 0.05}}
\usepackage[dvipsnames]{xcolor}
\usepackage{mathtools}
\usepackage{amsmath}
\usepackage{amsfonts}
\usepackage{amssymb}
\usepackage{bbold}
\usepackage{upgreek}
\usepackage{bm}
\usepackage{soul}
\long\def\exclude#1{}
\usepackage{orcidlink}
\usepackage{slashed}
\usepackage{microtype}
\usepackage{esint}

\newcommand{\bk}{{\bf k}}
\newcommand{\br}{{\bf r}}
\newcommand{\bp}{{\bf p}}
\newcommand{\bn}{{\bf n}}
\newcommand{\GF}{G_{\rm F}}

\begin{document}
\title{Neutrino Flavor Refraction From Virtual Beta Processes}

\author{Damiano F.\ G.\ Fiorillo \orcidlink{0000-0003-4927-9850}}
\email{damiano.fiorillo@gssi.it}
\affiliation{Gran Sasso Science Institute (GSSI), Viale Francesco Crispi 7, 67100 L’Aquila, Italy}

\author{Georg~G.~Raffelt~\orcidlink{0000-0002-0199-9560}}
\affiliation{Max-Planck-Institut f\"ur Physik, Boltzmannstr.~8, 85748 Garching, Germany}

\begin{abstract}
Slow neutrino flavor instabilities require energy-dependent flavor splittings, provided by neutrino masses through $\omega_E=\Delta m^2/2E$ and by the nonlocal refractive shift $\delta_E$ from the finite $W$-boson mass. We identify another such CP-even contribution from forward scattering through virtual beta processes $\nu_\ell n\to\ell^-p\to\nu_\ell n$ and $\overline\nu_\ell p\to\ell^+n\to\overline\nu_\ell p$. This contribution, traditionally neglected due to its loop suppression relative to $\delta_E$, is enhanced by the large baryon density and the high energy of the virtual states, yielding $\nu_e$--$\nu_\tau$ splittings that can exceed both $\omega_E$ and $\delta_E$ near a supernova neutrinosphere. It represents the previously neglected energy-dependent part of the $WW$ box contribution, whose energy-independent part dominates the familiar CP-odd $\nu_\mu$--$\nu_\tau$ radiative splitting.
\end{abstract}

\maketitle

{\bf\textit{Introduction}}---Ordinary electrically neutral matter, consisting of neutrons and equal densities of protons and electrons, induces a refractive energy shift for electron neutrinos of \cite{Wolfenstein:1977ue, Langacker:1982ih}
\begin{equation}\label{eq:matter-potential}
V=\pm\sqrt2\GF\Bigl(n_e-\frac{n_n}{2}\Bigr),
\end{equation}
where $n_e$ and $n_n$ are the net electron and neutron densities. The lower sign is for antineutrinos. The first term arises from the low-energy limit of forward scattering of the type $\overline\nu_e e^-\to W^-\to\overline\nu_e e^-$ and its crossed process; the second term from $Z^0$ exchange on neutrons. The neutral-current contributions from protons and electrons cancel. Therefore, matter is birefringent in the $\nu_e$--$\nu_\mu$ and $\nu_e$--$\nu_\tau$ sectors through the relative energy shift \smash{$\lambda=\sqrt2\GF n_e$}.

While this effect is tiny, it can be comparable to the energy splitting caused by neutrino mass differences, $\omega_E=\Delta m^2/2E$. When neutrinos propagate through a slowly varying matter density, an adiabatic level crossing can cause large flavor conversion even for a small mixing angle---the celebrated MSW effect \cite{Mikheyev:1985zog}. Its practical relevance, notably for solar neutrinos, arises from a conspiracy between the smallness of $\GF$ and of neutrino masses.

Over the years, several small corrections have been identified that could become important when the refractive splitting vanishes at leading order. One example is $\nu_\mu$--$\nu_\tau$ refraction, which in normal matter is dominated by radiative corrections \cite{Botella:1986wy, Mirizzi:2009td, Huang:2023nqf}. They cause a potential difference $\sqrt2\GF n_B Y_\tau^{\rm eff}$ equivalent to a tau-lepton abundance
\begin{equation}\label{eq:botella}
Y_\tau^{\rm eff}=\frac{3\sqrt2\GF m_\tau^2}{(2\pi)^2}
\biggl[\log\biggl(\frac{m_W^2}{m_\tau^2}\biggr)-1+\frac{Y_n}{3}\biggr],
\end{equation}
where $Y$ denotes the abundance of a species relative to baryons and $n_B$ is the baryon number density. The smallness of $Y_\tau^{\rm eff}\simeq2.7\times10^{-5}$ makes this effect negligible in oscillation experiments~\cite{Esteban-Pretel:2007ncu, Huang:2025apv}. In a supernova (SN) core, it is superseded by the presence of real muons \cite{Bollig:2017lki}, largely neglected in the older literature. Outside the neutrinosphere, the radiative correction can cause a $\nu_\mu$--$\nu_\tau$ MSW crossing \cite{Dighe:1999bi, Akhmedov:2002zj, Esteban-Pretel:2007ncu} and affect three-flavor collective evolution \cite{Fogli:2008fj, Dasgupta:2010ae}, although the practical impact appears to be limited.

Another example is the early universe, where the small matter-antimatter asymmetry strongly suppresses the weak potentials of Eq.~\eqref{eq:matter-potential}. The leading flavor-dependent refraction then arises from the finite $W$-boson mass in scattering on electrons and positrons, producing a non\-local energy shift $-\delta_E$ for $\nu_e$ and $\overline\nu_e$ with \cite{Notzold:1987ik}
\begin{equation}\label{eq:nonlocal}
\delta_E=
\frac{8\sqrt{2}\GF E}{3m_W^2}
(\varepsilon_{e^-}+\varepsilon_{e^+}).
\end{equation}
Here $E$ is the neutrino energy and $\varepsilon_{e^\pm}$ are the energy densities of $e^\pm$, assumed to be ultrarelativistic. As the effect is the same for neutrinos and antineutrinos, we call it CP-even, in contrast to the CP-odd terms of Eqs.~\eqref{eq:matter-potential} and \eqref{eq:botella}. In matter-dominated environments, $\delta_E$ is usually a tiny correction to the leading matter potential.

In contrast to this received wisdom, our companion paper \cite{Fiorillo:2026bce} shows that the nonlocal term can be crucial for collective neutrino flavor instabilities. Three types of instabilities of the neutrino plasma have been identified: slow \cite{Samuel:1993uw, Samuel:1993uw, Duan:2006an, Hannestad:2006nj, Fiorillo:2024pns, Fiorillo:2025ank, Fiorillo:2025kko}, fast \cite{Sawyer:2005jk, Sawyer:2015dsa, Izaguirre:2016gsx, Fiorillo:2024bzm, Fiorillo:2024uki, Fiorillo:2025npi}, and collisional \cite{Johns:2021qby}. Very recently, a new class of instabilities of flavor-nondiagonal plasmas \cite{Johns:2025yxa, Kost:2026ckc} was identified, the phase-twist instability \cite{Fiorillo:2026bwb, Mukherjee:2026xyw}, whereas the traditional ones apply to neutrino plasmas beginning in a flavor-diagonal state.

Slow instabilities, our main focus, were originally associated with neutrino mass differences. However, the essential ingredient is an energy-dependent splitting among neutrino flavors~\cite{Fiorillo:2025kko,Raffelt:2025wty,Fiorillo:2026gzy}. Near and below the neutrino decoupling region of a SN, the nonlocal term $\delta_E$ can be an order of magnitude larger than $\omega_E$ and thus become the main driver of slow instabilities, which can occur even without neutrino masses.

When both neutrinos and antineutrinos participate in collective flavor evolution, it is convenient to associate the latter with modes of negative energy $E$. The energy-independent CP-odd terms then cause a common precession of $\nu$ and $\overline\nu$ flavor coherence, even though the actual refractive shifts have opposite signs. These terms then remain energy independent across the entire signed-energy spectrum. The opposite behavior occurs for the CP-even terms, which enter the flavor evolution equations with opposite signs for $\nu$ and $\overline\nu$ modes, even though the physical energy shifts have the same sign. Counterintuitively, therefore, it is the CP-even nature of both $\omega_E$ and $\delta_E$ that favors slow instabilities.

The significance of these energy splittings becomes physically transparent if we interpret flavor instabilities in terms of stimulated emission of flavor waves \cite{Fiorillo:2026bce}. While subluminal waves can be emitted by massless neutrinos through Cherenkov radiation, giving rise to fast instabilities \cite{Fiorillo:2024bzm, Fiorillo:2024uki, Fiorillo:2025npi, Fiorillo:2026byh}, small energy splittings among flavors can kinematically enable the emission of superluminal waves \cite{Fiorillo:2024pns, Fiorillo:2025ank, Fiorillo:2025zio, Fiorillo:2025kko}. The energy-independent CP-odd terms shift the energy of the flavor transition and that of the emitted wave by the same amount and thus cancel from the energy-conservation condition~\cite{Fiorillo:2024pns,Fiorillo:2025npi}. In contrast, the CP-even terms $\omega_E$ and $\delta_E$ modify the emission and absorption kinematics and can thus drive slow instabilities.

We here identify yet another contribution, relevant in the same SN region as $\delta_E$, that is likewise energy dependent and CP-even to leading order in $E$. It arises from forward scattering on neutrons $\nu_\ell n\to p\ell^-\to\nu_\ell n$ and protons $\overline\nu_\ell p\to n\ell^+\to\overline\nu_\ell p$, where $\ell=e$, $\mu$, or $\tau$. While the forward-scattering amplitude is of order $\GF^2$ and thus seemingly suppressed relative to the nonlocal term, this suppression can be compensated by the large baryon density and the large energies of the virtual intermediate states. The effect distinguishes flavors through the mass of the charged lepton in the virtual intermediate state, even in the absence of real muons and tau leptons.

\begin{figure}
    \centering
    \includegraphics[width=\columnwidth]{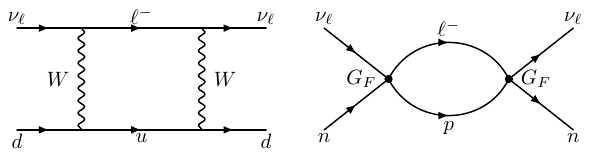}
    \caption{Second-order forward scattering of a neutrino $\nu_\ell$.
    \emph{Left}: Traditional $WW$ box diagram \cite{Botella:1986wy, Mirizzi:2009td, Huang:2023nqf},
    whose energy-independent part dominates the radiative splitting
    of Eq.~\eqref{eq:botella}.
    \emph{Right}: Hadronic low-energy representation whose
    energy-dependent part we calculate dispersively.}
    \label{fig:ww-box}
\end{figure}

At the quark level, these processes correspond to the $WW$ box diagram \cite{Inami:1980fz} shown in Fig.~\ref{fig:ww-box}, whose energy-independent part dominates the radiative splitting of Eq.~\eqref{eq:botella} \cite{Botella:1986wy, Mirizzi:2009td, Huang:2023nqf}. The energy dependence of this diagram was already pointed out by Botella et al.\ \cite{Botella:1986wy} in their footnote 20, but was neglected because it provides only a small correction to the energy-independent term. For slow flavor instabilities, however,  precisely this previously neglected contribution matters.

For the energy-dependent part, which we determine for the first time here, the quark picture cannot be applied. The virtual energies of the intermediate states are not so large as to be treated as individual quark constituents, especially for the $\nu_e$--$\nu_\mu$ energy splitting. Yet, for the $\nu_e$--$\nu_\tau$ splitting, the virtual states are energetic enough that they cannot be taken as protons and neutrons; the right panel of Fig.~\ref{fig:ww-box} is in this sense schematic. The calculation thus involves an intricate regime, with virtual intermediate states probing energies both below
and above the confinement scale.

Fortunately, we can circumvent this difficulty altogether and rely on the measured neutrino--nucleon cross sections instead. By this method, we calculate the effect of virtual charged-current processes for the low-energy conditions of the SN environment. To this end, we relate neutrino refraction to measured neutrino–nucleon cross sections, using the optical theorem to connect the imaginary part of the forward-scattering amplitude to the cross sections and the Kramers–Kronig relations to connect its real and imaginary parts. This is a standard approach that, in neutrino physics, was previously used in
Ref.~\cite{Goldberg:1998pv}.

{\bf\textit{Dispersive calculation}}---Previous studies of radiative corrections to neutrino refraction, notably those leading to Eq.~\eqref{eq:botella}, include the $WW$ box as well as other one-loop diagrams in the limit of vanishing external momenta \cite{Botella:1986wy, Mirizzi:2009td, Huang:2023nqf}. The resulting energy-independent refraction corresponds, through radiatively corrected coupling constants, to an effective local current-current interaction. The transition from quarks to nucleons is achieved using the net quark densities $n_u=2n_p+n_n$ and $n_d=n_p+2n_n$. 

By contrast, the energy-dependent part of the $WW$ box probes the nucleon dynamical response. We resort to a dispersive approach, which avoids treating the intermediate hadronic states explicitly. The propagation of a neutrino $\nu_\ell$ of flavor $\ell$ is governed by its retarded self-energy $\Sigma_\ell(E)=\Sigma_{R,\ell}(E)+i\Sigma_{I,\ell}(E)$. The real part $\Sigma_{R,\ell}$ gives the refractive energy shift, while the imaginary part the relaxation rate. Denoting the absorption and production rates of $\nu_\ell$ by $\Gamma_{a,\ell}$ and $\Gamma_{p,\ell}$, we find $\Sigma_{I,\ell}=-\Gamma_\ell/2$ with $\Gamma_\ell=\Gamma_{a,\ell}+\Gamma_{p,\ell}$, as shown in Ref.~\cite{Weldon:1983jn}.

Because of its retarded nature, the self-energy obeys the Kramers--Kronig relation at fixed momentum $\bp$,
\begin{equation}\label{eq:original_dispersion_relation}
    \Sigma_{R,\ell}(E,\bp)=\frac{1}{\pi}
    \fint_{-\infty}^{+\infty}dE'\,
    \frac{\Sigma_{I,\ell}(E',\bp)}{E'-E}.
\end{equation}
However, for ultrarelativistic neutrinos, we may evaluate the self-energy on the vacuum light cone $E=|\bp|$ and thus need a relation in which energy and momentum vary together. The appropriate generalization, familiar from electromagnetic refraction in media with spatial dispersion, follows from relativistic causality~\cite{leontovich1961generalization}. While retardation requires $\Sigma(t,\br)$ to vanish for $t<0$, relativistic causality requires it to vanish for $t<|\br|$. Therefore, for a unit vector $\bn$, the function
\begin{eqnarray}
    \tilde{\Sigma}_\beta(\omega,\bk)&=&
    \int dt\,d^3\br\,\Sigma(t,\br)
    e^{i\omega(t-\beta\bn\cdot\br)-i\bk\cdot\br}
    \nonumber\\[1.0ex]
    &=&\Sigma(\omega,\bk+\beta\omega\bn)
\end{eqnarray}
is analytic in the upper-half complex $\omega$ plane for \smash{$|\beta|<1$}, since $t-\beta\bn\cdot\br\geq0$ throughout the support of the integrand. It thus obeys a Kramers--Kronig relation at arbitrary $\bk$. Setting $\bk=0$ and taking the limit $\beta\to1$, we recover the form of Eq.~\eqref{eq:original_dispersion_relation} with the self-energy evaluated everywhere on the vacuum light cone, $\Sigma_\ell(E)\equiv\Sigma_\ell(E,E\bn)$.

Using the signed-energy convention introduced earlier, we include antineutrinos as modes of negative energy, so that their relaxation rate is $\overline\Gamma_\ell(E)=-2\Sigma_{I,\ell}(-E)$ for $E>0$. We are only interested in the splitting between two flavors, \smash{$\widetilde{\Delta}_E^{\ell\ell'}=\Sigma_{R,\ell}(E)-\Sigma_{R,\ell'}(E)$}, not the individual shifts, which substantially reduces the ultraviolet sensitivity of the integral. Moreover, as discussed in the Introduction, the energy-independent part has already been calculated \cite{Botella:1986wy, Mirizzi:2009td, Huang:2023nqf}. We thus consider only the energy-dependent part $\Delta_E^{\ell\ell'}=\widetilde{\Delta}_E^{\ell\ell'} -\widetilde{\Delta}_0^{\ell\ell'}$, for which
\begin{equation}
    \Delta_E^{\ell\ell'}=\frac{E}{\pi}
    \fint_{-\infty}^{+\infty}\frac{dE'}{E'}
    \frac{\Sigma_{I,\ell}(E')-\Sigma_{I,\ell'}(E')}
    {E'-E}.
\end{equation}
The subtraction of the energy-independent piece further improves the ultraviolet convergence.

The integral is dominated by virtual energies $|E'|\gg E$. Typical SN neutrino energies are of order $10\,\mathrm{MeV}$, whereas charged-current reaction rates grow rapidly with energy and differ substantially among flavors up to energies comparable with the respective charged-lepton production thresholds. We may therefore neglect $E$ in the denominator and combine the contributions from positive and negative energies to obtain
\begin{equation}
    \Delta_E^{\ell\ell'}\simeq
    -\frac{E}{2\pi}\int_0^{\infty}\frac{dE'}{{E'}^2}
    \left[\Gamma_\ell+\overline\Gamma_\ell
    -\Gamma_{\ell'}-\overline\Gamma_{\ell'}\right](E').
\end{equation}
The large virtual energies dominating the integral also render degeneracy and nuclear-medium effects negligible. The relaxation rates thus follow from vacuum cross sections on individual nucleons \smash{$\Gamma_\ell(E)=\sum_{N=n,p}n_N\sigma_{\nu_\ell N}(E)$} and \smash{$\overline\Gamma_\ell(E)=\sum_{N=n,p}n_N\sigma_{\bar\nu_\ell N}(E)$}, where $\sigma_{\nu_\ell N}$ and $\sigma_{\bar\nu_\ell N}$ are the inclusive charged-current cross sections.

For very large virtual energies, $E'\gg m_\mu,m_\tau$, the cross sections for different flavors become increasingly similar, suppressing the integrand. The dominant contribution thus comes from energies comparable to the production threshold of the heavier charged lepton among $\ell$ and $\ell'$. For $\Delta_E^{e\mu}$, the characteristic scale $E'\sim100\,\mathrm{MeV}$ remains small enough to justify the quasielastic approximation, whereas for $\Delta_E^{e\tau}$ and $\Delta_E^{\mu\tau}$, at GeV-range energies, we rely on measured neutrino--nucleon cross sections.

{\bf\textit{Electron--muon sector}}---For quasielastic scattering, $\nu_\ell n\to\ell^-p$ and $\overline\nu_\ell p\to\ell^+n$, the cross sections are identical in the limit of heavy nucleons with identical masses,
\begin{equation}
    \sigma_{\nu_\ell n}(E)
    =\sigma_{\overline\nu_\ell p}(E)
    =\frac{\GF^2\cos^2\theta_{\rm C}}{\pi}\bigl(1+3g_A^2\bigr)
    E\sqrt{{E}^2-m_\ell^2}
\end{equation}
for $E>m_\ell$, and zero otherwise. Here $\theta_{\rm C}$ is the Cabibbo angle and $g_A\simeq1.27$ the axial-vector coupling. The sum of the $\nu$ and $\overline\nu$ relaxation rates thus depends only on the baryon density $n_B=n_n+n_p$, and not on $Y_p$.

Neglecting the electron mass, the dispersive integral
can be performed analytically, since
\begin{equation}
    \int_0^\infty dE'\left[
    1-\sqrt{1-\frac{m_\mu^2}{{E'}^2}}\,
    \Theta(E'-m_\mu)\right]=\frac{\pi m_\mu}{2}.
\end{equation}
About two thirds comes from energies below the muon production threshold. Overall, we find
\begin{equation}
    \Delta_E^{e\mu}\simeq
    -\frac{\GF^2\cos^2\theta_{\rm C}(1+3g_A^2)}{4\pi}
    n_Bm_\mu E.
    \label{eq:electron_muon_splitting}
\end{equation}
The splitting is linear in both the neutrino energy
and the muon mass.

Comparing this splitting with the nonlocal matter contribution $\delta_E$ of Eq.~\eqref{eq:nonlocal}, with $\varepsilon_e=\varepsilon_{e^-}+\varepsilon_{e^+}$ we find
\begin{equation}
    \frac{|\Delta_E^{e\mu}|}{\delta_E}
    \simeq \frac{3\GF m_W^2\cos^2\theta_{\rm C}(1+3g_A^2) }
    {32\sqrt{2}\pi}\frac{n_Bm_\mu}{\varepsilon_e}
    \simeq \frac{0.93\,\mathrm{MeV}}{\varepsilon_e/n_B}.
\end{equation}
The ratio is independent of neutrino energy and depends only on the $e^\pm$ energy density per baryon. 
For the representative SN conditions at $r\simeq50\,\mathrm{km}$ considered in our companion paper~\cite{Fiorillo:2026bce}, $\rho=5\times10^{11}\,\mathrm{g}\,\mathrm{cm}^{-3}$, $Y_e=0.1$, and $T=6\,\mathrm{MeV}$, we find $\varepsilon_e/n_B\simeq2.3\,\mathrm{MeV}$. The dispersive splitting thus amounts to about 40\% of the nonlocal matter contribution and reinforces it.

{\bf\textit{Electron--tau sector}}---For $\nu_e$--$\nu_\tau$ splitting, we cannot use the quasielastic approximation as the threshold for tau production on a nucleon at rest is $m_\tau+m_\tau^2/(2m_N)\simeq3.5\,\mathrm{GeV}$, well into the inelastic regime. Neglecting the difference between neutron and proton targets, we use the sum of the inclusive neutrino and antineutrino cross sections per nucleon $\sigma_\ell=\sigma_{\nu_\ell N}+\sigma_{\bar\nu_\ell N}$. The proton--neutron difference is hard to disentangle experimentally, but can be estimated theoretically. In the End Matter, we consider a simple parton model that approximately reproduces the measured cross sections and also predicts a weak dependence on the proton fraction~$Y_p$.

The $\nu_e$ cross section increases quadratically at low energies and then almost linearly~\cite{PDG:2026}. In this regime, $\sigma_{\nu_\mu N}(E)\simeq0.68\times10^{-38}\, E\,\mathrm{cm}^2/\mathrm{GeV}$ and $\sigma_{\bar\nu_\mu N}(E)\simeq0.33\times10^{-38}\, E\,\mathrm{cm}^2/\mathrm{GeV}$. Summing and matching with the quadratic quasielastic behavior yields $\sigma_e(E)\simeq AE\min\left(E/E_0,1\right)$, where $A\simeq10^{-38}\,\mathrm{cm}^2/\mathrm{GeV}$, while
\begin{equation}
    E_0=\frac{\pi A}{\GF^2\cos^2\theta_{\rm C}(1+3g_A^2)}
    \simeq110\,\mathrm{MeV}.
\end{equation}
The constant $A$ is basically determined by $\GF^2$ and $m_N$. In the End Matter, we derive it in a simple parton model of the nucleon and find
\begin{equation}\label{eq:A_constant}
    A=\frac{2\GF^2\cos^2\theta_{\rm C}m_N}{3\pi}
\end{equation}
in excellent agreement with the measured value.

For the $\nu_\tau$ cross section, we turn to Fig.~3 (bottom) in Ref.~\cite{Kretzer:2002fr}, showing the ratio between the charged-current cross sections for $\nu_\tau$ and $\nu_\mu$. Motivated by these results, we approximate
\begin{equation}
    \sigma_e(E)-\sigma_\tau(E)
    \simeq \sigma_e(E)
    \min\left(1,\sqrt{\frac{\Lambda_\tau}{E}}\right),
\end{equation}
with an effective suppression scale $\Lambda_\tau\simeq6\,\mathrm{GeV}$, so that
\begin{equation}
    \Delta_E^{e\tau}\simeq-\frac{An_BE}{2\pi}
    \left(3+\log\frac{\Lambda_\tau}{E_0}\right).
    \label{eq:electron_tau_splitting}
\end{equation}
The dependence on $\Lambda_\tau$ is logarithmic, in contrast to the linear dependence on $m_\mu$ in the electron--muon sector. This difference arises from the charged-current cross section growing linearly rather than quadratically with energy in the relevant regime.

Comparing again with the nonlocal matter contribution, we find
\begin{equation}
    \frac{|\Delta_E^{e\tau}|}{\delta_E}
    \simeq \frac{3 A m_W^2}{16\sqrt{2}\pi \GF}
    \frac{n_B}{\varepsilon_e}
    \left(3+\log\frac{\Lambda_\tau}{E_0}\right)
    \simeq \frac{4.2\,\mathrm{MeV}}{\varepsilon_e/n_B}.
\end{equation}
For the same SN conditions as earlier, the dispersive splitting is nearly twice as large as the nonlocal one, more than four times larger than~$\Delta_E^{e\mu}$. Like for the CP-odd term of Eq.~\eqref{eq:botella}, the large tau mass makes the electron--tau sector particularly sensitive to dispersive corrections.

To trace the origin of this enhancement, we use Eq.~\eqref{eq:A_constant}. The Fermi constant can be expressed as $\GF=\pi\alpha_W/\sqrt{2}m_W^2$,
where $\alpha_W=\alpha/\sin^2\theta_W\simeq1/30$ is the weak fine-structure constant, so that
\begin{equation}
    \frac{|\Delta_E^{e\tau}|}{\delta_E}
    \simeq \frac{\alpha_W\cos^2\theta_{\rm C}}{16\pi}
    \frac{m_Nn_B}{\varepsilon_e}
    \left(3+\log\frac{\Lambda_\tau}{E_0}\right).
\end{equation}
The first factor entails a suppression of order $\alpha_W$, which is why one might have expected this refractive contribution to be smaller than the nonlocal splitting. The second factor, however, provides a large enhancement because the baryon rest-mass energy density far exceeds the electron--positron energy density. Ultimately, this enhancement arises because virtual charged-current processes distinguish $\nu_e$ and $\nu_\tau$ up to energies of several GeV, despite the low energies of the refracting neutrinos.

{\bf\textit{Sign of the energy splitting}}---The newly determined energy splitting from virtual beta processes is negative, i.e., it lowers the energy of a $\nu_e$ or $\overline\nu_e$ relative to their heavy-flavor counterparts. The nonlocal shift $-\delta_E$ has the same sign. For normal mass ordering, the vacuum term $\omega_E$ also works in this direction, so that all three energy-dependent CP-even contributions reinforce each other. For the refractive terms, one can establish their signs by careful bookkeeping, but a more illuminating argument follows from the dispersion relation itself.

For an individual flavor, the dispersion integral relates the refractive energy shift to the relaxation rate. In both the nonlocal matter effect and the virtual beta processes considered here, the main contributions to the integral arise from virtual energies much larger than the neutrino energy $E$. Expanding to first order in $E$ yields
\begin{equation}
    \Sigma_{R,\ell}(E)-\Sigma_{R,\ell}(0)
    \simeq -\frac{E}{2\pi}
    \int_{-\infty}^{+\infty}dE'\,
    \frac{\Gamma_\ell(E')}{E'^2}.
\end{equation}
Since the relaxation rate is positive, the coefficient of $E$ is negative. The electron flavor is shifted downward most, in the nonlocal case because of the absence of heavy charged leptons in the medium, and in the virtual beta case because of their large production thresholds. Both refractive contributions thus reinforce each other.

{\bf\textit{Discussion}}---Neutrino dispersion in dense matter is governed by the electroweak potential of Eq.~\eqref{eq:matter-potential}, which causes energy splittings broadly in the eV range within a SN core. The splitting $\omega_E=\Delta m^2/2E$ caused by neutrino masses, on the other hand, is broadly in the peV range and thus vastly smaller. For this reason, it was thought that flavor conversion is completely suppressed in a SN core \cite{Wolfenstein:1979ni} until neutrinos pass through the outer stellar layers and encounter an MSW crossing.

Later it was realized that the large neutrino--neutrino refraction can engender instabilities of neutrino flavor coherence~\cite{Pantaleone:1992eq,Samuel:1993uw,Duan:2010bg}, and such collective evolution need not be suppressed by matter refraction~\cite{Duan:2006an}, whose leading effect is a common precession of all neutrino and antineutrino flavor modes. In particular, slow instabilities, traditionally thought to be driven by $\omega_E$, are probably the earliest to develop in a SN after collapse~\cite{Fiorillo:2025gkw}.

In other words, the scale $\omega_E$, which is small not only compared with neutrino energies but also compared with the already tiny Wolfenstein potential, can still have macroscopic consequences in a SN core. Therefore, other extremely small neutrino energy shifts can compete with it. In our companion paper \cite{Fiorillo:2026bce}, we have recently shown that the standard nonlocal refractive effect caused by the finite $W$-boson mass is an example of a previously neglected correction that can be more important than $\omega_E$. Although it is a tiny correction to the Wolfenstein potential, it is energy-dependent and CP-even and thus has the same symmetry properties as $\omega_E$.

Here we have identified and evaluated yet another contribution of this type, the energy-dependent part of the well-studied radiative corrections, which are of order $\GF^2$ and thus small compared with the Wolfenstein potential, which is of order $\GF$. The previously neglected energy-dependent and CP-even part, although much smaller than its CP-odd counterpart, is comparable to the other CP-even terms. Like so many other apparent conspiracies of scales in this field, this $\GF^2$ term can compete with the nonlocal $\GF/m_W^2$ term because the former is multiplied by the baryon rest-mass energy density, the latter by the smaller electron--positron energy density.

For representative conditions in the neutrino decoupling region, the new refractive splitting amounts to about 40\% of the nonlocal matter term in the electron--muon sector and nearly twice that contribution in the electron--tau sector. Thus, not only can the new effect be much more important than neutrino masses for slow instabilities, but it also introduces a pronounced difference between the electron--muon and electron--tau sectors that would not arise from the atmospheric mass splitting alone.

Collisional instabilities~\cite{Johns:2021qby,Liu:2023pjw, Liu:2023vtz, Akaho:2023brj, Fiorillo:2023ajs, Zaizen:2025ptx, Wang:2025vbx}, caused by different damping rates for $\nu_e$ and $\overline\nu_e$, are modified by CP-even refraction. The competing effect of neutrino mass splittings has explicitly been investigated~\cite{Johns:2021qby, Johns:2022yqy, Xiong:2022zqz, Lin:2022dek, Froustey:2025nbi, Fiorillo:2025zio, Froustey:2026vhm}, but in the relevant regions are subdominant to refractive splittings. The main drivers of collisional instabilities are beta processes. Curiously, these are precisely the same processes that produce our new CP-even refractive term. Beta processes here have two faces: they drive collisional instabilities through their dissipative effect and modify them through their refractive effect. Both slow and collisional instabilities remain to be studied more systematically in the SN environment. Our new refractive term is an indispensable ingredient.

{\bf\textit{Acknowledgments}}---DFGF is funded by the European Union (ERC, NEPTUNE, No.\ 101301124). Views and opinions expressed are those of the author(s) only and do not necessarily reflect those of the European Union or the European Research Council. Neither the European Union nor the granting authority can be held responsible for them. GGR acknowledges the German Research Foundation (DFG) through the Collaborative Research Centre ``Neutrinos and Dark Matter in Astro- and Particle Physics (NDM),'' Grant SFB--1258--283604770 and under Germany’s Excellence Strategy through the Cluster of Excellence ORIGINS EXC--2094--390783311.

\bibliographystyle{bibi}
\bibliography{references}

\onecolumngrid

\clearpage

\begin{center}
\textbf{\large End Matter}
\end{center}
\bigskip
\twocolumngrid

{\textbf{\textit{Simple parton model for neutrino--nucleon scattering}}---In the main text, we use the measured neutrino--nucleon cross sections to infer the refractive energy splittings. However, these measurements refer to cross sections averaged over protons and neutrons. Our calculation, therefore, applies to symmetric matter with $Y_p=0.5$, but otherwise may require composition-dependent corrections. For an estimate, we use a simple parton model for inelastic neutrino--nucleon scattering.

For the neutrino--quark scattering channel
$\nu_e d\to e^- u$, the cross section follows from
the effective interaction Hamiltonian density
\begin{equation}
    \mathcal H_{\rm int}=
    \frac{\GF\cos\theta_{\rm C}}{\sqrt{2}}
    \bigl[\bar e\gamma^\alpha(1-\gamma^5)\nu_e\bigr]
    \bigl[\bar u\gamma_\alpha(1-\gamma^5)d\bigr]
    +\mathrm{h.c.}
\end{equation}
Neglecting fermion masses, we find for the squared matrix element, averaged over the initial quark spin, 
$|\mathcal M|^2=16\GF^2\cos^2\theta_{\rm C}\hat s^2$,
where $\hat s$ is the squared center-of-mass energy
of the neutrino--quark system.
The elementary cross sections are thus
\begin{subequations}
\begin{eqnarray}
    \sigma_{\nu d}&=&\sigma_{\bar\nu\bar d}
    =\frac{\GF^2\cos^2\theta_{\rm C}\hat s}{\pi},
    \\
    \sigma_{\nu\bar u}&=&\sigma_{\bar\nu u}
    =\frac{\GF^2\cos^2\theta_{\rm C}\hat s}{3\pi}.
\end{eqnarray}
\end{subequations}
The factor of $1/3$ in the second line arises from
the angular dependence $(1+\cos\theta)^2/4$ of the
squared matrix element in the center-of-mass frame,
in contrast to the isotropic scattering in the first line.

In a frame in which the nucleon is ultrarelativistic, the quark momentum is approximately $x$ times the nucleon momentum, so that $\hat s=2xm_NE$, with $E$ the neutrino energy in the nucleon rest frame. The cross section for scattering on a nucleon is obtained by summing incoherently over its constituents. Since the elementary cross sections are proportional to $x$, they depend only on the momentum fractions carried by the various quark species. Denoting by
\begin{equation}
    U_p=\int_0^1 dx\,x u(x)\quad\hbox{and}\quad
    D_p=\int_0^1 dx\,x d(x)
\end{equation}
the fractions of the proton momentum carried by up and down quarks, and analogously by $\bar U_p$ and $\bar D_p$ those carried by antiquarks, we obtain
\begin{subequations}
\begin{align}
    \sigma_{\nu p}&=
    \frac{2\GF^2 \cos^2 \theta_{\rm C} m_NE}{\pi}
    \left(D_p+\frac{\bar U_p}{3}\right),\\
    \sigma_{\bar\nu p}&=
    \frac{2\GF^2 \cos^2 \theta_{\rm C} m_NE}{\pi}
    \left(\bar D_p+\frac{U_p}{3}\right).
\end{align}    
\end{subequations}
The neutron cross sections follow by interchanging up and down quarks. We have neglected heavier quark flavors as well as the dependence of the parton distributions on the momentum transfer.

We are interested in the sum of neutrino and antineutrino cross sections. Introducing $f_{u,p}=U_p+\bar U_p$ and $f_{d,p}=D_p+\bar D_p$, we find
\begin{subequations}
\begin{align}
    \sigma_p&=
    \frac{2\GF^2 \cos^2\theta_{\rm C} m_NE}{\pi}
    \left(f_{d,p}+\frac{f_{u,p}}{3}\right),\\
    \sigma_n&=
    \frac{2\GF^2 \cos^2\theta_{\rm C} m_NE}{\pi}
    \left(f_{u,p}+\frac{f_{d,p}}{3}\right).
\end{align}    
\end{subequations}
At the crudest level of approximation, we may assume that half of the nucleon momentum is carried by gluons and the other half is equally distributed among the three valence quarks, so $f_{u,p}=1/3$ and $f_{d,p}=1/6$. Below, we use the measured parton distribution functions to validate these simple numbers. Using them we find
\begin{subequations}
    \begin{eqnarray}
      \sigma_p&=&\frac{5\GF^2 \cos^2\theta_{\rm C} m_NE}{9\pi}
      \\
    \sigma_n&=&\frac{7\GF^2 \cos^2\theta_{\rm C} m_NE}{9\pi}.  
    \end{eqnarray}
\end{subequations}
For $Y_p=0.5$, we therefore obtain
\begin{eqnarray}
    A&=&\frac{\sigma_p+\sigma_n}{2E}
    =\frac{2\GF^2\cos^2\theta_{\rm C} m_N}{3\pi}
    \nonumber\\
    &\simeq& 1.00\times10^{-38}\,
    \frac{\mathrm{cm}^2}{\mathrm{GeV}},
\end{eqnarray}
in remarkable agreement with the measured value used in the main text.

More generally, for a medium with proton fraction $Y_p$, the effective cross section per nucleon is
$\sigma=(1-Y_p)\sigma_n+Y_p\sigma_p$. The corresponding coefficient of the linear cross section is
\begin{equation}
    A(Y_p)=A(1/2)
    \left[
    1+\frac{f_{u,p}-f_{d,p}}{2(f_{u,p}+f_{d,p})}(1-2Y_p)
    \right].
\end{equation}
The coefficient of $1-2Y_p$ is $1/6$ in our simple valence-quark model. More realistically, we may use the CT18 parton distributions tabulated in Table III of Ref.~\cite{Hou:2022ajg} at a factorization scale of $1.3~\mathrm{GeV}$. The momentum fractions carried by
valence quarks and antiquarks are
\begin{subequations}
    \begin{align}
    U_p-\bar U_p&=0.325,& \bar U_p&=0.0284,\\
    D_p-\bar D_p&=0.134,& \bar D_p&=0.0361.
\end{align}
\end{subequations}
Therefore, $f_{u,p}=0.382$ and $f_{d,p}=0.206$, yielding
\begin{equation}
    \frac{f_{u,p}-f_{d,p}}{2(f_{u,p}+f_{d,p})}
    \simeq 0.15,
\end{equation}
very close to our naive estimate.

Thus, while the individual neutrino and antineutrino cross sections differ substantially between neutrons and protons, their sum is considerably less sensitive to the nucleon species. Normalizing the isoscalar cross section to the measured value used in the main text, our parton model suggests the correction
\begin{equation}
    A(Y_p)\simeq A(1/2)[1+0.15(1-2Y_p)].
\end{equation}
At low energies, the quasielastic cross sections for
$\nu_e n\to e^-p$ and $\bar\nu_e p\to e^+n$ are instead identical to leading order in the inverse nucleon mass. We therefore expect the isoscalar approximation adopted in the main text to introduce only a modest error, although the parton model cannot quantify this error in the intermediate resonance region.

We mention in passing that the CP-odd radiative refractive term of Eq.~\eqref{eq:botella} shows only a mild composition dependence. This energy-independent refractive shift depends primarily on the baryon density alone.

\end{document}